\documentclass{aa}  
\usepackage{graphicx}
\usepackage{txfonts}
\usepackage{multirow}
\usepackage{comment}
\usepackage{xspace}

\newcommand{\first}{$2209{+}236$\xspace}
\newcommand{\second}{$0657{+}172$\xspace}
\newcommand{\ts}{$\theta_\mathrm{scatt}\,\,$}

\usepackage{url}
\usepackage[breaklinks=true]{hyperref}
\newcommand{\orcid}[1]{\protect\href{https://orcid.org/#1}{\protect\includegraphics[width=8pt]{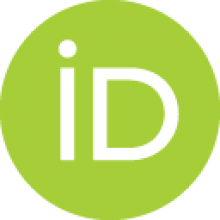}}}

\usepackage[table,dvipsnames]{xcolor}

\begin{document} 

\title{No scattering substructure detected in RadioAstron observations of quasars 0657$+$172 and 2209$+$236}

\author{
    Mikhail M. Lisakov \inst{\ref{pucv}}\corrauth{mikhail.lisakov@pucv.cl} 
    \orcid{0000-0001-6088-3819}
    \and
    Petr A. Voitsik \inst{\ref{asc}} \email{voitsik@gmail.com}
    \orcid{0000-0002-1290-1629}
    \and 
    Ivan D. Litovchenko \inst{\ref{asc}} \email{grosh@asc.rssi.ru} 
    \orcid{0009-0002-4683-8442}
    \and
    Sergey Pilipenko \inst{\ref{asc}} \email{sergey.f77@gmail.com} 
    \orcid{0000-0002-8346-4200}
    \and
    Michael D. Johnson \inst{\ref{bhi},\ref{cfa}} \email{mjohnson@cfa.harvard.edu}  
    \orcid{0000-0002-4120-3029}
    \and
    Yuri Y. Kovalev \inst{\ref{mpifr}} \email{yykovalev@gmail.com}
    \orcid{0000-0001-9303-3263}
}

\institute{
    Instituto de F\'{i}sica, Pontificia Universidad Cat\'{o}lica de Valpara\'{i}so, Casilla 4059, Valpara\'{i}so, Chile \label{pucv}
    \and
    Astro Space Center, Lebedev Physical Institute, Profsouznaya 84/32, Moscow 117997, Russia \label{asc} 
    \and
    Black Hole Initiative at Harvard University, 20 Garden Street, Cambridge, MA 02138, USA\label{bhi}
    \and
    Center for Astrophysics | Harvard \& Smithsonian, 60 Garden Street, Cambridge, MA 02138, USA\label{cfa}
    \and
    Max Planck Institute for Radio Astronomy, Auf dem Hügel 69, D--53121 Bonn, Germany \label{mpifr}
}

\date{Received xxx xx, 2026; accepted xxx xx, 2026}

\abstract
{Space-Earth very long baseline interferometry (VLBI) observations make it possible to resolve the scattering disk and directly observe the signal from refractive substructure -- often referred to as refractive noise -- on the longest baselines. Because this signal can mimic intrinsic small-scale source structure, it must be properly accounted for; however, distinguishing between the two remains challenging.}
{We aim to distinguish intrinsic source structure from the effects of refractive noise in extreme-resolution VLBI experiments.}
{We utilized dedicated RadioAstron observations of two compact quasars, 0657$+$172 and 2209$+$236, at 6 and 18~cm, detecting the sources on baselines up to 14~Earth diameters. Each observation spanned 2\,--\,4 days to completely cover half of the RadioAstron orbit. We analyzed the calibrated fringe amplitudes, ranging from ground-ground out to the longest ground-space baselines. We fitted models consisting of varying numbers of Gaussian components and accounted for refractive noise using numerical simulations of the scattering screen.}
{We found that at 18~cm, both sources are well described by three Gaussian components, which accurately capture their structure. For 0657$+$172, only if the source is modeled as a single circular Gaussian can the longest-baseline detections be explained by refractive noise, assuming realistic parameters for the scattering medium (\ts$=0.76$~mas and an inner scale $r_\mathrm{in}=100$--$1000$~km), while the best model shows no significant contribution from substructure. Conversely, for 2209$+$236, none of the models required a refractive noise contribution to explain the data. Furthermore, in all cases, the derived brightness temperatures are exceptionally high, though they remain below the inverse-Compton limit.
Both sources at 6~cm are fitted with two Gaussian components, and the effect of refractive scattering is negligible.}
{We found that for these two sources their detections at extremely long baselines correspond to the intrinsically small source structure rather than the contribution of the substructure of the refractive scattering. This result should be considered when analyzing sparse space VLBI data. Within the best-fitted models, the brightness temperature of the jet features does not exceed the Compton-catastrophe limit.}

   \titlerunning{Dissecting AGNs with RadioAstron}

   \maketitle
   \nolinenumbers

\section{Introduction}
The ionized interstellar medium alters the propagation of radio waves traveling from a source to a telescope, producing effects such as scintillation \citep[e.g.,][]{1984A&A...134..390R}, angular broadening \citep[e.g.,][]{1974ApJ...192..193C}, and substructure in the scattered image \citep[e.g.,][]{NarayanGoodman89,GoodmanNarayan89}. It was only recently recognized that refractive substructure is observable not just in point sources (e.g., pulsars) but also in more extended sources, for example compact active galactic nuclei \citep[AGNs;][]{Gwinn_2014,Johnson_Gwinn_2015, 2026MNRAS.548ag655P, 2026ApJ..1003L...4P}. In very long baseline interferometry (VLBI) observations, this substructure manifests as persistently nonzero visibility amplitudes on long baselines, even those that would completely resolve the un-scattered source. Consequently, this substructure can mimic compact intrinsic features, potentially leading to erroneously high estimates of brightness temperature. Extensive discussions of this phenomenon are presented in \cite{NarayanGoodman89}, \cite{GoodmanNarayan89}, \cite{Johnson_Gwinn_2015}, \cite{johnson_framework_2016}, and \cite{johnson_scattering_2018}.

To identify refractive substructure, the scattering disk must be resolved by a VLBI array. For typical sightlines at $\lambda=18~\mathrm{cm}$, the scattering disk is approximately $300~\mu\mathrm{as}$ in diameter, which is roughly a factor of ten smaller than the angular resolution limit of ground-based VLBI at this wavelength \citep{NE2001,Johnson_Gwinn_2015}. As a result, space VLBI becomes crucial for exploring substructure in all but the most strongly scattered sources, such as Sagittarius~A$^\ast$ \citep{Gwinn_2014,Ortiz_2016}. In this study, we utilized space VLBI observations of two compact quasars, \second (J0700+1709) and \first (J2212+2355), performed with RadioAstron \citep{Kardashev_2013} on baselines up to 180\,000~km to study the detectability of refractive noise and its impact on the measured brightness temperatures. 

{The brightness temperature of compact radio sources is a useful measure to describe surface brightness and can be compared with theoretical predictions for the equipartition values or the Compton-catastrophe limit \citep{Readhead_1994}.} In VLBI observations, the minimum measurable size is limited by the angular resolution to $\theta_\mathrm{lim} \approx \lambda / B$, where $B$ is the maximum projected baseline length. For ground-based VLBI, the physical diameter of the Earth limits the maximum measurable brightness temperature to approximately $10^{12.5}$\,K for a typical flux density of 1\,Jy. Higher values can be directly obtained only via space VLBI \citep{2005AJ....130.2473K}, where at least one antenna orbits the Earth, or by indirect measurements, such as those utilizing interstellar scintillation \citep[e.g.,][]{2008ApJ...689..108L}.

{In space VLBI observations} it has been demonstrated that some quasars indeed exhibit $T_\mathrm{b} > 10^{13}$\,K \citep{2000PASJ...52..975F, 2004ApJ...616..110H, Kovalev16, Gomez16} within the most compact features of their jets. This poses a challenge to our current understanding of the physics of relativistic jets. Specifically, interpreting these RadioAstron measurements strictly in terms of intrinsic emission might require Doppler factors significantly higher than those typically inferred from monitoring superluminal components with ground-based VLBI, thus demanding an alternative explanation. On the other hand, refractive substructure, if robustly detected, can attribute the smallest apparent structures to the effects of the scattering screen rather than the source itself. Consequently, accurately accounting for interstellar scattering is crucial for drawing robust conclusions about jet physics.

This paper presents our findings for two RadioAstron targets: \second~($z = 1.08$ \citep{0657_redshift}, $D_L = 7.3$\,Gpc, Galactic latitude $b = 9.58\degr$) and \first~($z = 1.125$ \citep{2209_redshift}, $D_L = 7.7$\,Gpc, Galactic latitude $b = -26.09\degr$).

\section{Data and observations} \label{sec:observations}
The two targets presented in this paper were selected from a sample of quasars detected by RadioAstron on space-Earth baselines exceeding 10~Earth diameters (ED). On such extended baselines, the scattering disk of a strongly scattered source should be well resolved. 

\subsection{RadioAstron observations}

\begin{figure*}
    \centering
    \includegraphics[width=0.48\textwidth]{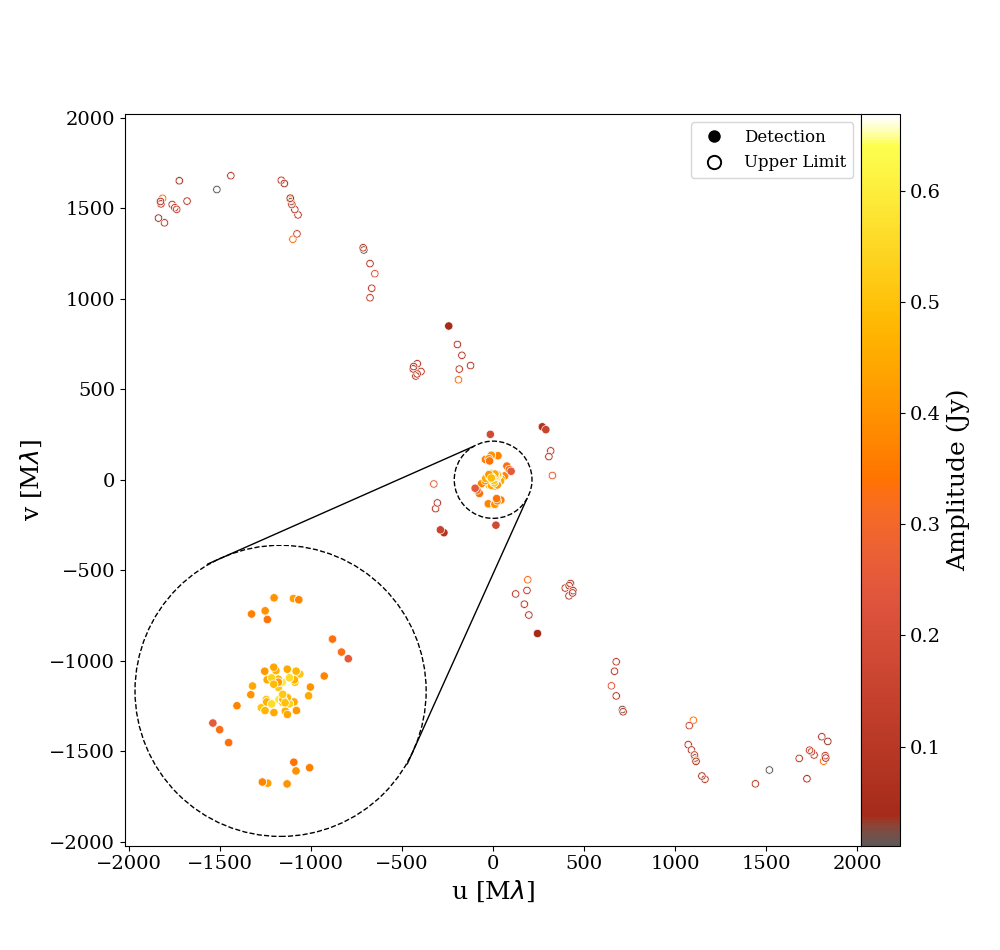}
    \includegraphics[width=0.48\textwidth]{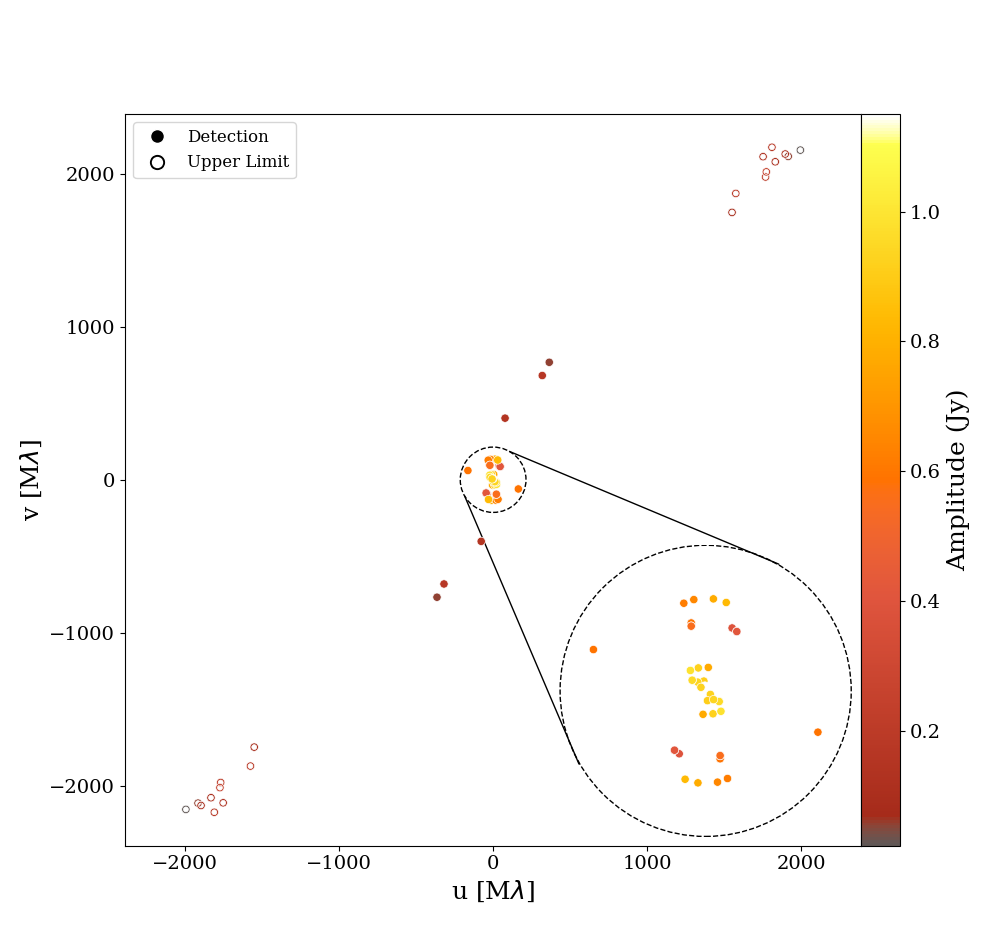}\\
    \includegraphics[width=0.48\textwidth]{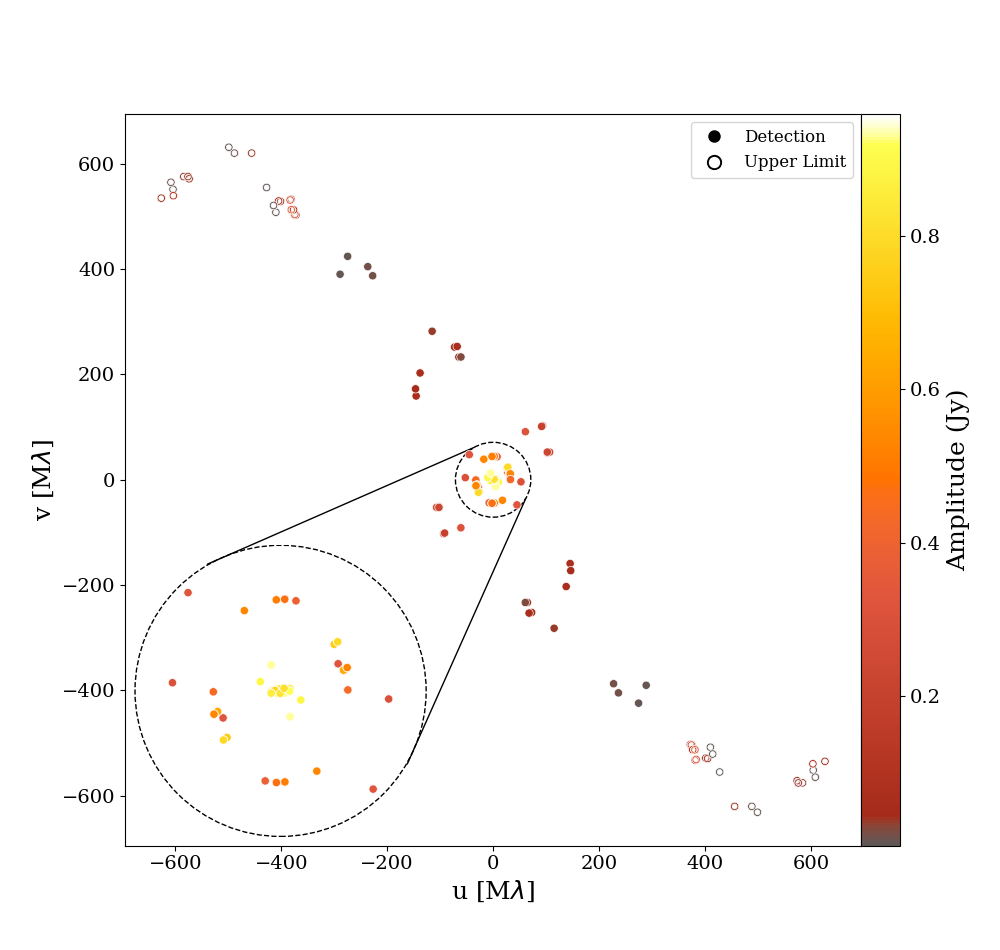}
    \includegraphics[width=0.48\textwidth]{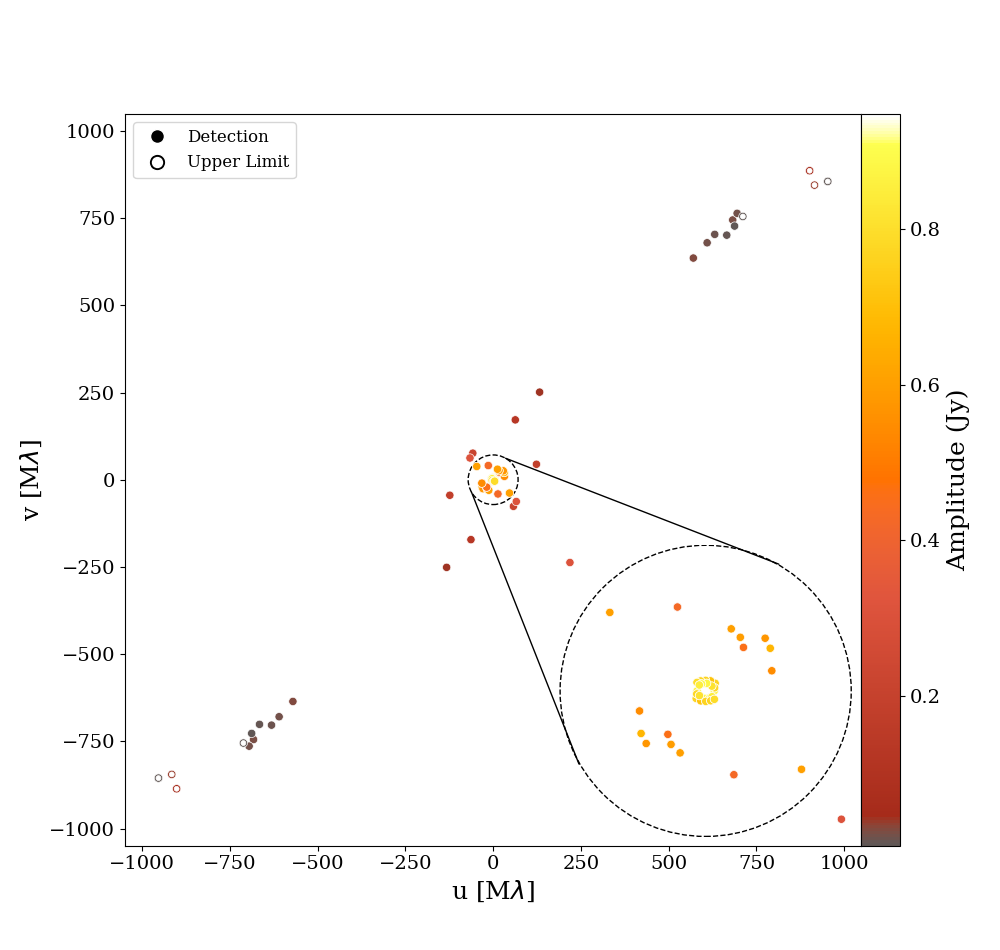}
    \caption{$uv$-coverage achieved during the RadioAstron observations for \second (\textit{left column}) and \first (\textit{right}). \textit{Top row}: 4.8\,GHz data. \textit{Bottom}: 1.67\,GHz data. Color represents correlated amplitudes. Fringe detections are plotted with filled circles, and non-detections with open circles. A projected baseline of 1~ED is denoted by the dashed circle. The ground-array baselines are shown in the insets.}
    \label{fig:uvplot}
\end{figure*}

\begin{table*}[t]
    \caption{Rags28 observation summary.}
    \label{tab:observations}
    \centering
    \begin{tabular}{c|p{2cm}|c|c|c|c|c|c|c}
         Source &  Date range & N & On-source time & Max baseline & Max $B_C$  & Max $B_L$  & Max C detection & Max L detection \\
         \hline
         \second & Feb 17, 2018 Feb 22, 2018 & 12 & 4~h & 11.4~ED & 2.43~G$\lambda$ & 0.81~G$\lambda$ & 0.77~G$\lambda$ & 0.51~G$\lambda$\\
         \second & Mar 23, 2018 Mar 29, 2018 & 18 & 6~h & 11.8~ED & 2.52~G$\lambda$ & 0.84~G$\lambda$ & 0.94~G$\lambda$ & 0.51~G$\lambda$  \\
         \first  & Nov 14, 2017 Nov 15, 2017 & 8 & 2.7~h & 14.3~ED & 3.05~G$\lambda$ & 1.02~G$\lambda$ & 0.14~G$\lambda$ & 1.02~G$\lambda$\\
         \first  & Dec 02, 2017 Dec 04, 2017 & 9 & 3~h & 17.5~ED & 3.73~G$\lambda$ & 1.24~G$\lambda$ & 0.75~G$\lambda$ & 0.98~G$\lambda$ \\
    \end{tabular}
    \tablefoot{The maximum scheduled baseline is indicated in ED (1~ED $\approx 12\,800$~km) and in gigawavelengths (G$\lambda$) for both the 6\,cm ($B_C$) and 18\,cm ($B_L$) bands. The final two columns provide the maximum projected baselines on which fringes were successfully detected.}
\end{table*}

RadioAstron observations (project code Rags28) of \first and \second were conducted in 2017--2018 during periods of predicted favorable $uv$-coverage, as summarized in Table~\ref{tab:observations}. In each epoch, the observation covered approximately half of the Space Radio Telescope (SRT) orbit (3--4~days), enabling us to probe baselines ranging from $<1$~ED up to 17.5~ED. Due to the thermal constraints of the SRT \citep{Kardashev_2013, 2014CosRe..52..373V, 2015CosRe..53..186B}, we performed the observations by alternating 20--45~minutes of on-source recording with 2--4~hours of cooling.  Observations on  consecutive days were typically performed with the same set of ground-based telescopes, so we scheduled them at the same sidereal time to enable the exact correspondence of projected baselines for the sake of more precise amplitude calibration. We conducted 47 observational segments, which yielded a total of 16~hours of on-source SRT time, observed simultaneously in the C band (6\,cm, 4.8\,GHz, left circular polarization) and L band (18\,cm, 1.67\,GHz, right circular polarization; \citealt{Kardashev_2013}). In addition to the SRT, 19 ground-based telescopes participated in our observations, as listed in Table~\ref{tab:telescopes}.

\begin{table}[]
    \caption{Ground telescopes participating in the Rags28 observations.}
    \label{tab:telescopes}
    \centering
    \begin{tabular}{c|c|c|c}
 Telescope & N & Time (hours) & RefAnt \\
 \hline
 Arecibo (AR)        &    11 & 3.7 & y\\
 Badary (BD)        &     2 & 0.7 &  \\
 Ceduna (CD)        &     6 &  2.0 &  \\
 Effelsberg (EF)        &    23 &  7.6 & y \\
 Green Bank (GB)        &    72 & 11.7 & y \\
 Hartebeesthoek (HH)       &    24 &  8.0 & y \\
 Irbene-16 (IB)       &    27 &  9.0 &  \\
 Irbene-32 (IR)       &    21 &  7.0 &  \\
 Medicina (MC)       &    11 & 3.7 & y \\
 Mopra (MP)       &     1 & 0.3 &  \\
 Noto (NT)       &    11 & 3.7 & y \\
 Svetloe (SV)       &     9 &  3.0 &  \\
 Tidbinbilla (TB)       &     3 &  1.0 &  \\
 Torun (TR)       &    46 & 15.3 &  \\
 Warkworth (WW)       &     1 & 0.3 &  \\
 Westerbork  (WB1)        &    34 & 11.3 &  \\
 Yebes (YS)       &     4 & 1.3 & y \\
 Zelenchukskaya  (ZC)    &     1 & 0.3 &  \\
 \hline
    \end{tabular}
    \tablefoot{N indicates the number of observed segments. Time indicates the total on-source observing time for the telescope within the project. The RefAnt flag indicates telescopes with the most stable and accurate calibration, which were prioritized as reference antennas. Only one Westerbork Synthesis Radio Telescope (WSRT) antenna participated in our observations.}
\end{table}

The data were correlated using the software correlator at the Astro Space Center (ASC) of the Lebedev Physical Institute \citep{Likhachev_2017}. Notably, our observations were conducted shortly after the failure of the on-board hydrogen maser. Consequently, frequency synchronization was performed either by utilizing the on-board rubidium frequency standard (RB mode) or by transmitting a reference frequency tone from a ground-station H-maser in a closed-loop configuration (coherent, or CH, mode; \citealt{Kardashev_2013}). The two synchronization methods demonstrated comparable performance, allowing us to successfully detect fringes on the longest space-ground baselines (see Table~\ref{tab:CHvsRB}). Post-processing, which included fringe fitting, complex bandpass calibration, and a priori amplitude calibration of the correlated data, was performed using the PIMA software package \citep{Petrov_2011}.

\begin{table}[]
    \caption{Maximum baseline detections in CH and RB modes.}
    \label{tab:CHvsRB}
    \centering
    \begin{tabular}{c|c|c}
 Source (band) & Closed-loop (CH) & Rubidium (RB) \\
 \hline
 \second (L-band)        &     7.1~ED & 7.2~ED \\
 \second (C-band)        &     3.6~ED &  4.4~ED \\
 \first (L-band)       &    13.8~ED & 14.3~ED \\
     \end{tabular}
\end{table} 

Because the observing segments were executed independently with large time gaps, routine phase connection across gaps was not feasible. Therefore, in the following analysis, we rely exclusively on visibility amplitudes. For the a priori amplitude calibration, we utilized system temperature ($T_\mathrm{sys}$) measurements gathered from every participating telescope, including the SRT.

\subsection{Amplitude calibration}\label{sec:calib}

Due to the limited number of ground telescopes scheduled per band in each observing session, it was virtually impossible to perform amplitude self-calibration to correct residual amplitude errors and ensure calibration integrity. Consequently, we paid special attention to the a priori amplitude calibration of each telescope. Amplitude calibration was performed using either ANTAB files generated from the field-system log files or by supplying default system equivalent flux density values when system temperature ($T_\mathrm{sys}$) measurements were faulty or unavailable. Since 2012, the amplitude calibration of the 6~cm and 18~cm receivers on board SRT has not changed and has demonstrated excellent stability over the mission's operational lifetime \citep{Kovalev_2014, 2022AstBu..77..326K}. Therefore, we attribute any amplitude anomalies to issues with the participating ground telescopes. 

The first step in our calibration quality assessment was to compare the system temperatures (or system equivalent flux densities) measured at individual telescopes during the Rags28 project with those obtained from other experiments throughout the RadioAstron mission \citep[e.g.,][]{2020AdSpR..65..705K}. The results of this assessment are reflected in Table~\ref{tab:telescopes}. Several telescopes were found to possess extremely stable amplitude calibration; hence, these were designated as reference antennas for the subsequent procedures. 

Obviously spurious data were flagged ({27\% in the L band and 13\% in the C band,} based on the fringe raw signal-to-noise ratio {and in cases when recovery procedures outlined further were not possible}), while ambiguous cases were inspected manually. Following the initial amplitude calibration, we identified two primary anomalies: severe discrepancies between the calibrated visibility amplitudes in right circular polarization (RCP) and left circular polarization (LCP), and simultaneous amplitude offsets in both polarizations. 

In the former case, typically only one polarization was miscalibrated. We identified the anomalous polarization by comparing it with measurements from other baselines with similar projected lengths and position angles. Subsequently, the faulty polarization data were flagged. 

In the latter case, to correct for large and persistent amplitude offsets, we isolated observing blocks where fringes were detected on at least four baselines at a given observing band involving at least four telescopes. Under the assumption that the source emission on short ground-ground baselines is dominated by a single circular Gaussian component, this redundancy allows us to derive a correction factor for a single anomalous antenna. This method enabled us to correct large amplitude offsets observed at Westerbork (WB) and Torun (TR) in 2018. 

We consider this approach valid because it was strictly applied to short ground-ground baselines where the source structure can be robustly approximated by a single Gaussian. In one particular observation (rags28ax at 18~cm), fringes were detected on seven baselines in the same polarization, allowing us to simultaneously derive amplitude corrections for both WB and TR. Furthermore, once the stable, long-term offset at WB was corrected, it became possible to fit for the amplitudes of TR, which exhibited a time-variable offset throughout our observations. Because both WB and TR participated extensively in this project, maximizing their data retention was highly desirable. 

We were only able to utilize this scaling approach for the 2018 observations of \second, as this dataset provided the necessary baseline redundancy. The derived mean amplitude scaling factor was 2.32 for WB and 0.53 for TR. We estimate that this scaling procedure introduced an additional amplitude uncertainty of 12\% for WB and 23\% for TR {measured as the standard deviation of the mean. This additional uncertainty was accounted for in the weights of the corresponding data}.  
 
After applying these global corrections, we inspected the data for remaining outliers and flagged several poorly calibrated points exhibiting nonphysical amplitude excesses or deficits on short baselines. Notably, no ground-space data were flagged during this procedure. Despite having a limited number of participating telescopes during any single observation, the large number of consecutive observing segments provided sufficient baseline redundancy to verify the overall integrity of the amplitude calibration. The final calibrated catalog, with all flags and corrections applied, can be provided upon request. 

\subsection{Ground-only VLBI data}
The primary purpose of using ground-only multifrequency VLBI data is to derive estimates for the total flux density of target sources during our observations, as well as to determine expected sizes of their apparent cores. The former is essential for constraining short-baseline amplitudes in the fitting process, while the latter provides an initial estimate of the core size and checks for any signs of refractive scatter broadening in the source. In the absence of scattering, the size of an apparent core in a jetted AGN should scale as $\theta_\mathrm{core} \propto \nu^{-1}$, where $\nu$ is the observing frequency \citep{Blandford_Konigl_1979, 1998A&A...330...79L}. However, if refractive scattering is present, scatter broadening becomes predominant at lower frequencies, resulting in a size relation of $\theta_\mathrm{core} \propto\nu^{-2}$ \citep[e.g.,][]{Blandford_Narayan_1985, 2017MNRAS.471.3563D}. Therefore, a power law index in the size-frequency dependence is a good marker of scattering. Typically, a combination of intrinsic and scattering-induced size scaling is observed \citep{KP22}. 

\begin{figure}
    \centering
    \includegraphics[width=\columnwidth]{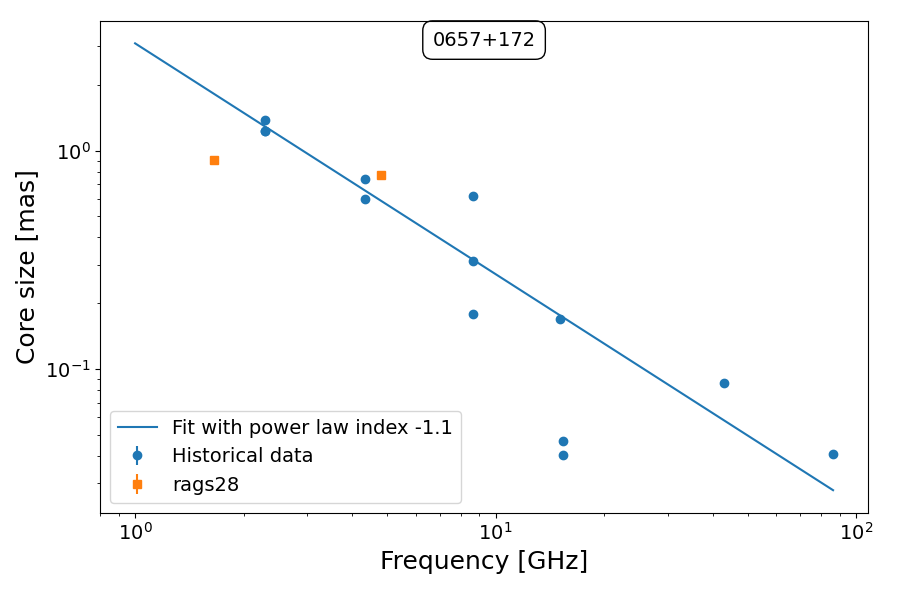}
    \includegraphics[width=\columnwidth]{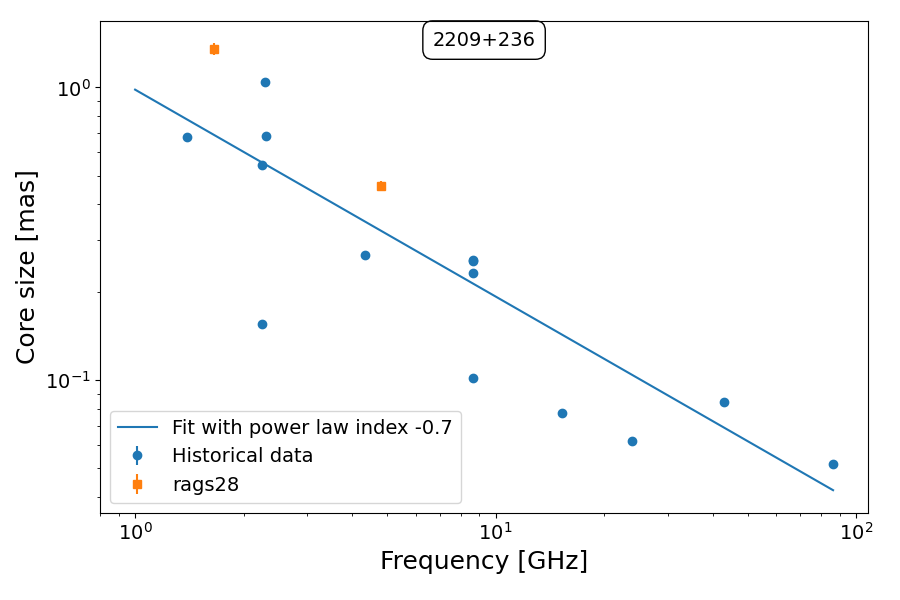}
    \caption{Size of the apparent VLBI core as a function of frequency for $0657+172$ (\textit{top}) and $2209+236$ (\textit{bottom}) from ground-only observations. Measurements at different frequencies are not simultaneous and span two decades. For neither source is there clear evidence of scattering based on ground-only observations. Orange squares represent the size of the strongest component from the fit of our space VLBI RadioAstron data.}
    \label{fig:freq_size}
\end{figure}

We have gathered core size measurements from using the data from the astrogeo.org database \citep{2025ApJS..276...38P} across eight frequencies ranging from 1.4 GHz to 86 GHz. These measurements are independent of each other and not concurrent with our RadioAstron observations. Figure~\ref{fig:freq_size} displays these measurements. The range of derived sizes at each frequency hints on the magnitude of uncertainty. For both sources, there is no evidence of refractive scattering impacting the measured sizes. Each dataset conforms to a single power law, with a power index close to unity. The plots clearly show that the core sizes obtained from fitting our space VLBI data (see Sect.~\ref{sec:model}) align with the expected values. However, since these data are not simultaneous with our RadioAstron observations and demonstrate significant scatter we decided to not utilize them to constrain our fitting beyond checking for global consistency.

\begin{table}[]
    \caption{Parameters of the brightest and the most compact component from model-fitting historical ground-only data from astrogeo.org.}
    \label{tab:ground_param}
    \centering
    \begin{tabular}{c|c|c|c|c|c}
        Source & Band & Flux & Size & $\theta_\mathrm{scatt}^\mathrm{NE2001}$ & $\theta_\mathrm{scatt}^\mathrm{KP22}$ \\
               &      &  Density &  &                                  &  \\ 
               &      &  (Jy)& (mas) & (mas)                                 & mas \\    
        \hline
        \second & C & 0.52 & 0.5 & $<0.1$ & $<0.1$ \\
        \second & L & 0.95 & 1.8 & 0.9 & $<0.1$\\
        \first  & C & 0.88 & 0.3 & $<0.1$  & $<0.1$\\
        \first  & L & 0.92 & 0.7 & 0.3  & $<0.1$\\
        \hline
    \end{tabular}
\end{table}

\begin{table}[]
    \caption{Relative quality metric ($w_\mathrm{NRMSE}$) of different models in the L band.}
    \label{tab:wnrmse}
    \centering
    \begin{tabular}{c|c|c|c|c}
        Source & G1 & G2 & G3 & G4  \\
        \hline
        \second & 0.222 & 0.120 & 0.100 & 0.099 \\
        \first  &  0.314 & 0.166 & 0.160 & 0.160 \\
    \end{tabular}
    \tablefoot{4G models did not show significant improvement of the metric compared to 3G and hence were not used.}
\end{table}

\section{Model}
\label{sec:model}
\subsection{Gaussian model}

\begin{table}
    \caption{Parameters of the best-fit Gaussian model components for \second and \first.}
    \label{tab:models_err}
    \centering
    \begin{tabular}{cccc}
         \multicolumn{4}{c}{\second, 4.8\,GHz}\\
         \hline
  Component & Size (mas) & Flux (Jy) & $T_\mathrm{b} (K)$\\
         C1 & 0.770$\pm$0.091       & 0.275$\pm$0.019     & 2.3e10$\pm$5.6e9 \\
         C2 & 0.171$\pm$0.011      & 0.189$\pm$0.024     & 3.2e11$\pm$5.8e10 \\
         \hline
         \multicolumn{4}{c}{\second, 1.67\,GHz}\\
         \hline
         L1 & 4.070$\pm$0.241      &  0.389$\pm$0.018    & 1.0e10$\pm$1.3e9\\
         L2 & 0.885$\pm$0.023      &  0.445$\pm$0.017    & 2.5e11$\pm$1.6e10\\
         L3 & 0.289$\pm$0.008      &  0.064$\pm$0.005    & 3.4e11$\pm$3.1e10\\
         \hline
         \hline
         \multicolumn{4}{c}{\first, 4.8\,GHz}\\
         \hline
  Component & Size (mas) & Flux (Jy) & $T_\mathrm{b} (K)$\\
         C1 & 0.460$\pm$0.019   & 0.752$\pm$0.015     & 1.7e11$\pm$1.5e10\\
         C2 & 0.076$\pm$0.015      & 0.145$\pm$0.016     & 1.2e12$\pm$5.1e11 \\
         \hline
         \multicolumn{4}{c}{\first, 1.67\,GHz}\\
         \hline
         L1 & 1.351$\pm$0.063       & 0.628$\pm$0.016     & 1.5e11$\pm$1.5e10\\
         L2 & 0.164$\pm$0.007      & 0.104$\pm$0.012     & 1.7e12$\pm$2.5e11\\
         L3 & 11.828$\pm$0.943     & 0.124$\pm$0.019     & 3.9e8$\pm$8.7e7\\
         \hline
    \end{tabular}
    \tablefoot{For 4.8\,GHz, the two-component (2G) models are presented. For 1.67\,GHz, the three-component (3G) models are presented.}
\end{table}

The two target sources were selected because their projected space-ground baselines lie predominantly along a single direction in the $uv$-plane, as shown in Fig.~\ref{fig:uvplot}. This configuration allowed us to slice the source structure primarily along one axis, justifying the use of simple, isotropic circular Gaussian models. 

A primary challenge in the model-fitting process was the vastly different number of ground-ground and ground-space baselines. This imbalance arose because there were significantly more detections on the shorter ground-ground baselines, and the ground array observed in both circular polarizations at each frequency. To address this and match the data obtained by the SRT, we restricted the 1.67\,GHz data to RR-correlations (RCP-RCP) and the 4.8\,GHz data to LL-correlations (LCP-LCP) for the fitting procedure. {This left us with 31 and 24 measurements in the L band and C band for \first, respectively, and 59 and 100 measurements in the L band and C band for \second, respectively.} Furthermore, we applied a uniform weighting scheme. The local density of measurements was calculated on a regular grid in the $uv$-plane, and each measurement was assigned a weight inversely proportional to the data density in its respective cell. Together, these two steps effectively balanced the influence of short and long baselines on the model fit. 

The fitting at each frequency was performed using three different models with a progressively increasing number of circular Gaussian components: one, two, three {or four}  (denoted 1G, 2G, 3G, and {4G}, respectively). The quality of the fit was quantified using a weighted normalized root mean square error ($w_\mathrm{NRMSE}$) metric (less is better):

\begin{equation}
    w_\mathrm{NRMSE} = \sqrt{\frac{\sum w'_i (A - A_\mathrm{model})^2} { \sum w'_i A^2}}
,\end{equation}

\noindent where $w'_i = w_i / \sum w_i$ is the normalized weight of each data point, $A$ represents the visibility amplitudes from the data, and $A_\mathrm{model}$ represents the model amplitudes. Because we modified the individual data weights via uniform weighting, the absolute value of this metric is not physically meaningful on its own; however, it serves as a robust relative indicator to compare the fit quality of different models applied to the same dataset.

For the C-band data of both sources, the best fits were achieved with the 2G model. In all tested C-band models, the level of refractive noise was found to be negligible, contributing less than $1~\mathrm{nJy}$ (see Sect.~\ref{sec:noise_pipeline}). 

For the L-band data, because the observing frequency is lower, we anticipated that refractive substructure could contribute significantly to the detections on the longest space-ground baselines. The $w_\mathrm{NRMSE}$ metric decreased considerably when the number of Gaussian components was increased from one to three, whereas adding a fourth component yielded no significant improvement; see Table~\ref{tab:wnrmse}. Consequently, our subsequent analysis only considers models with one, two, or three Gaussian components for both sources.

The 1G approach resembles the methodology most commonly employed when measuring $T_\mathrm{b}$ in the RadioAstron AGN survey \citep{2020AdSpR..65..705K} and by \cite{johnson_extreme_2016}. A 2G approach, similar to that used by \cite{2018MNRAS.474.3523P}, allowed us to better fit the intermediate baselines. However, it is apparent from Fig.~\ref{fig:newfit} (second row from the bottom) that detections on either intermediate or the longest baselines (see Table~\ref{tab:observations}) remain poorly fitted by the 2G model. No combination of weighting schemes and initial parameters resulted in a satisfactory 2G fit for these extremes. Ultimately, the 3G model provided the best fit for both sources (Fig.~\ref{fig:newfit}, bottom row). Adding a third component was sufficient to account for the detections on the middle and longest space-ground baselines, resulting in a robust and accurate fit. 

According to the standard conical jet model \citep{Blandford_Konigl_1979}, and assuming no refractive scattering ($\theta \propto \nu^{-1}$), the size of the optically thick core component should scale inversely with frequency. Given our observing bands, the core should be approximately three times larger at 1.67\,GHz than at 4.8\,GHz. Under the influence of scatter broadening, this size ratio would be expected to be even larger.

For \first, there is a clear cross-identification of the core at both frequencies (C1 and L1), yielding a size ratio of 2.9; see Table~\ref{tab:models_err}. The smaller components (C2 and L2) also show a size ratio of roughly 2. While this is theoretically possible for optically thin features, it is not generally expected. However, because the size of the L2 component is close to the expected angular resolution limit of the array at 1.67\,GHz, we do not rely on the size ratio of these smaller components for further conclusions. The size of the core is consistent with expectations derived from historical data. {Namely, the L-band observation performed on August 18, 2011, within the University College Cork Program \citep{2011arXiv1101.5942C, 2017MNRAS.468.4992P} and available at astrogeo.org} \footnote{{\url{https://astrogeo.org/cgi-bin/imdb_get_source.csh?source_name=2209\%2B236}}} {can be fitted with four Gaussian components with sizes of 16, 6, 0.8, and 0\,mas (point-like component). The beam size in this observation was $\approx6\times11$\,mas. Given negligible apparent speed of components measured by \cite{2019ApJ...874...43L} at 15\,GHz one should not expect dramatic changes in the source structure between 2011 and 2018 and ground-only modeling can be qualitatively compared to our results. We see that even though there is no one-to-one correspondence, the range of the sizes of model components is similar. Moreover, with formal ground-space resolution of $\approx0.2$\,mas coinciding with the direction of the jet, we are able to robustly measure the real size of the smallest component.} Therefore, we conclude that for \first, there is no detectable refractive scatter broadening, and its jet shape is close to conical. At 1.67\,GHz, a low-brightness, extended component (L3) is also detected. 

For \second, the jet structure contains two components with comparable {flux densities} at each frequency. However, their physical sizes are vastly different. Furthermore, the long-baseline projections were typically almost perpendicular to the jet direction of \second (see the $uv$-coverage in Fig.~\ref{fig:uvplot} and historical ground-only maps at astrogeo.org\footnote{{\url{https://astrogeo.org/cgi-bin/imdb_get_source.csh?source_name=0657\%2B172}}}). Because of this orientation, we do not expect clear amplitude beating,
{which typically appears when baselines align with the separation vector of a two-component source
\citep{1995ASPC...82..267P}}. Without visibility phases, this cannot be investigated further. We therefore applied the same fitting strategy to \second as we did for \first. 

When comparing the \second models at 1.67\,GHz and 4.8\,GHz, the presence of two similarly bright components at each frequency creates an ambiguity in cross-identification (see Table~\ref{tab:models_err}). If we cross-identify C1-L1 and C2-L2, the more compact and brighter pair (C2/L2) likely represents the core. In this scenario, the size scaling between frequencies is a factor of 5.3, yielding $\theta \propto \nu^{-1.6}$. This steep index implies that refractive scattering significantly affects the apparent component sizes. However, this interpretation requires a scattering disk size of $\theta_\mathrm{s} = 0.74$\,mas at 1.67\,GHz, which is unphysically larger than the derived size of component L3 itself. Furthermore, fixing $\theta_\mathrm{s} = 0.74$\,mas while fitting the 1.67\,GHz data fails to provide an adequate fit. Alternatively, if we cross-identify C1-L2 and C2-L3, the larger L1 component remains uniquely detected at 1.67\,GHz. Under this assumption, both matched pairs exhibit relatively high brightness temperatures, but the core size shows almost no dependence on frequency. While this contradicts the conventional Blandford-K\"onigl jet model, it could be explained if the core is a recollimation shock or if the jet undergoes rapid, non-conical expansion. However, at these low frequencies and for sources at $z \approx 1$, such scenarios are generally considered unlikely \citep{kovalev_jet_shapes}. {It should be noted that the jet of \second exhibits a $90^\circ$ change in apparent direction between 2.2\,GHz \citep{2012A&A...544A..34P} and 43\,GHz \citep{2020ApJS..247...57C}, which might be the reason for the ambiguity in the component identification between frequencies.} This ambiguity highlights the limitations of single-epoch, dual-frequency snapshot data and emphasizes the need for future multifrequency, phase-referenced imaging observations of \second to definitively map its spectral index distribution.

We tested the robustness of our derived models by performing a bootstrap analysis, fitting the models to randomly sampled 80\% subsets of the data. This procedure was repeated 1000 times for each model configuration, allowing us to search for alternative minima in the $w_\mathrm{NRMSE}$ parameter space. In all cases, the $w_\mathrm{NRMSE}$ calculated using the full 100\% dataset remained minimal for our selected best-fit models. The individual model fits resulting from this bootstrap procedure are plotted as a collection of gray lines in Fig.~\ref{fig:newfit}. 

Importantly, most visibility upper limits (non-detections) lie above the model-predicted values, confirming that the models are physically consistent with the array's sensitivity limits. The single exception is a RadioAstron-Green Bank non-detection of \first in the L band at 14.2~ED. Given that there were successful fringe detections at adjacent baselines of 13.8~ED and 14.3~ED, we conclude that this specific non-detection was likely caused by unaccounted operational issues at one of the participating telescopes. 

All fitted models, regardless of the number of Gaussian components, were subsequently used in our pipeline to investigate whether the longest-baseline detections could be attributed to refractive noise originating from scattering substructure.

\subsection{Refractive noise pipeline}
\label{sec:noise_pipeline}

To account for the possible contribution of refractive noise on the longest baselines, we performed full modeling of the refractive substructure introduced by a random phase screen. For this purpose, we utilized the pipeline described by \citet{johnson_framework_2016}, adopting a structure-function power index of $\alpha = 5/3$, which is characteristic of Kolmogorov turbulence.

Because the exact parameters of the interstellar medium are not known a priori, we conducted a parameter space search to determine how the noise root-mean-square (rms) depends on these variables and to assess whether any physically reasonable parameter combination could produce sufficient refractive noise to explain our data. We found that the screen-to-observer distance $D$ and the screen-to-source distance $R$ do not significantly affect the refractive noise level. Consequently, we reduced the dimensionality of our parameter space by fixing $D = 1$~kpc (a typical distance to a scattering screen within our Galaxy) and $R = 7.5$~Gpc (the average luminosity distance to both sources). The outer scale of the turbulence power spectrum was also found to have a negligible effect on the noise level, so it was fixed at $r_\mathrm{out} = 10^{14}$~cm ($\approx 6$~AU).

Conversely, the scattering size $\theta_\mathrm{s}$ and the inner scale of the turbulence $r_\mathrm{in}$ severely affect the refractive noise. As expected, higher values of $\theta_\mathrm{s}$ result in higher noise levels. However, $\theta_\mathrm{s}$ cannot be arbitrarily large. Because refractive scatter broadening increases the apparent size of any intrinsic source feature, $\theta_\mathrm{s}$ cannot exceed the measured size of the smallest component in our fitted Gaussian models. To conservatively maximize the estimated level of refractive noise for each model, we set $\theta_\mathrm{s}$ equal to the size of its smallest respective component. 

Finally, we evaluated $r_\mathrm{in}$ over the range $10^7~\mathrm{cm} < r_\mathrm{in} < 10^{13}~\mathrm{cm}$. We found that larger values of $r_\mathrm{in}$ lead to higher refractive noise amplitudes. In turbulence theory, $r_\mathrm{in}$ corresponds to the typical physical scale at which disturbances propagating from larger scales dissipate into heat. For most lines of sight through the Galaxy, this value is theoretically bounded between $10^7$ and $10^8$~cm \citep{Armstrong_1995, Gwinn_2014, johnson_scattering_2018}. Therefore, we adopted $r_\mathrm{in} = 10^8$~cm (1000~km) to maximize the potential impact of the refractive noise. 

\begin{figure*}
    \centering
    \includegraphics[width=0.4\textwidth]{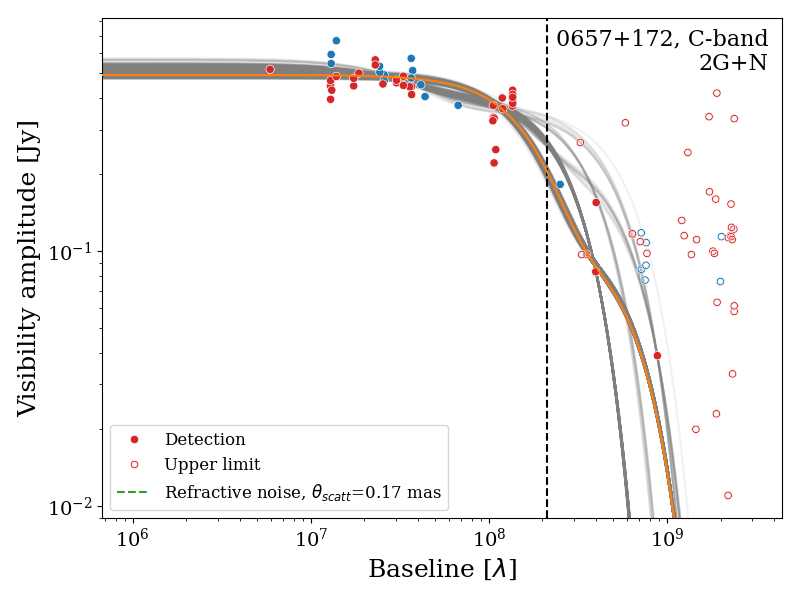}
    \includegraphics[width=0.4\textwidth]{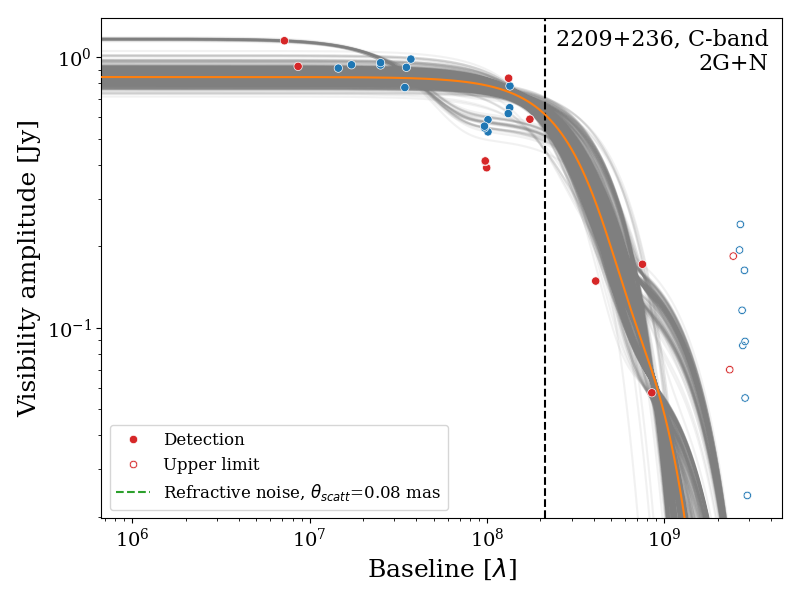}\\
    \includegraphics[width=0.4\textwidth]{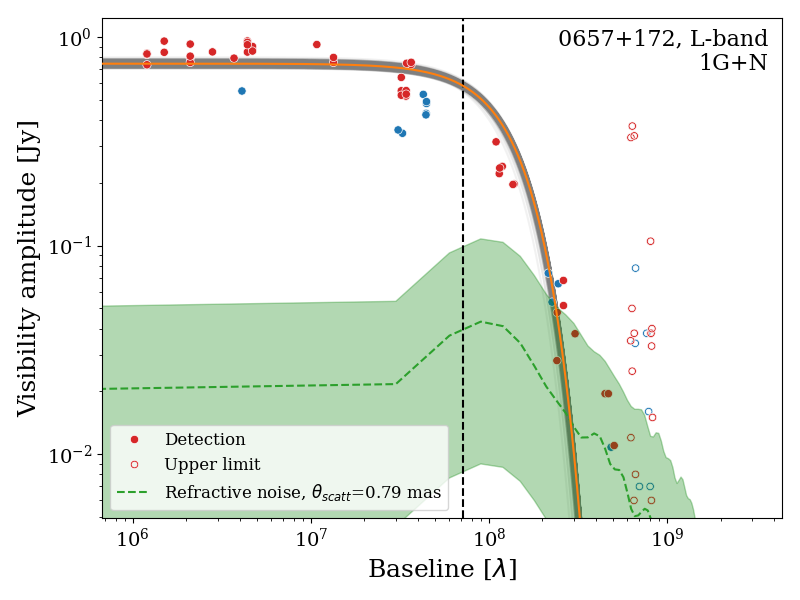}
    \includegraphics[width=0.4\textwidth]{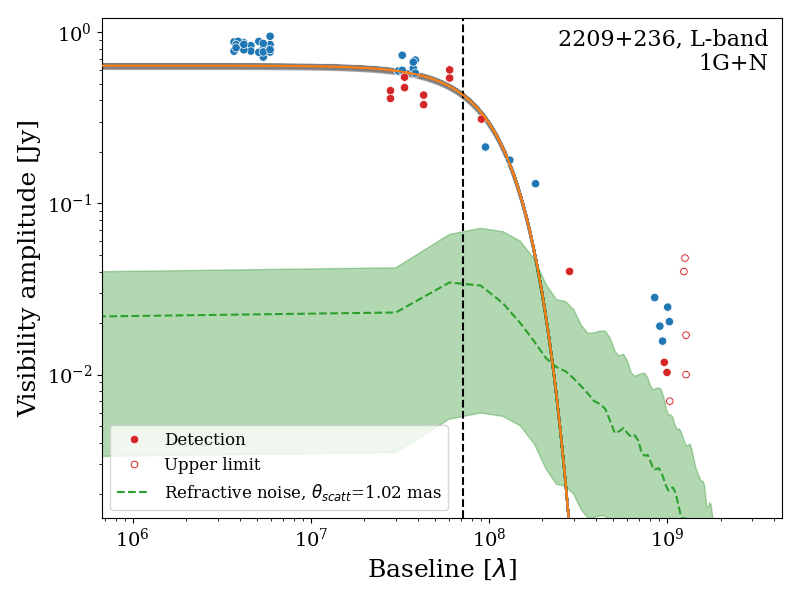}\\
    \includegraphics[width=0.4\textwidth]{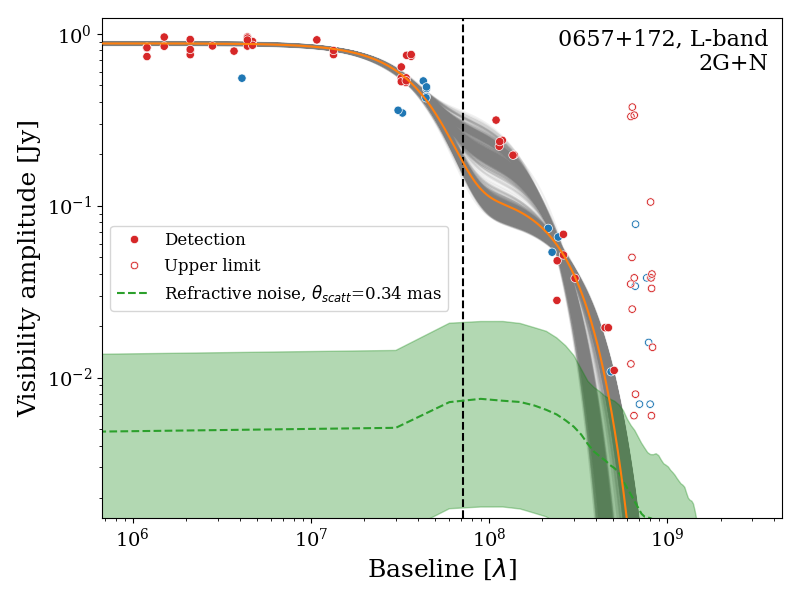}
    \includegraphics[width=0.4\textwidth]{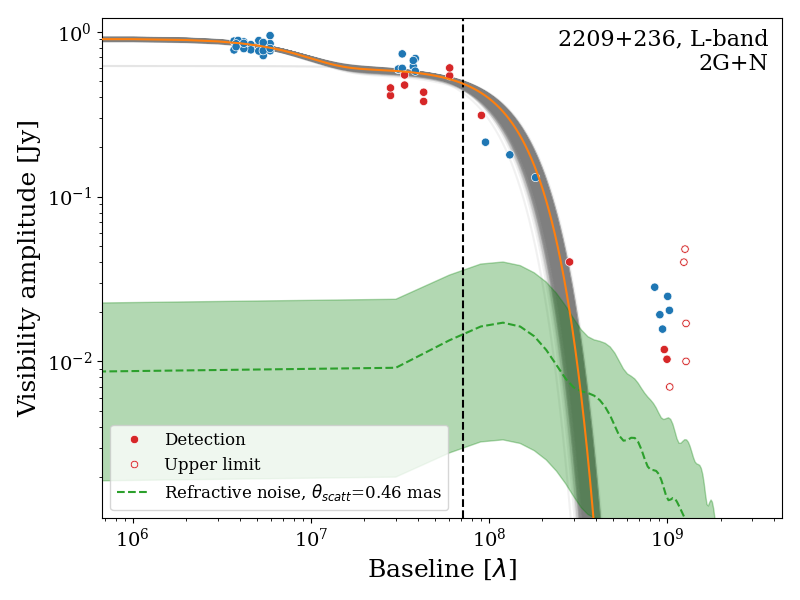}\\
    \includegraphics[width=0.4\textwidth]{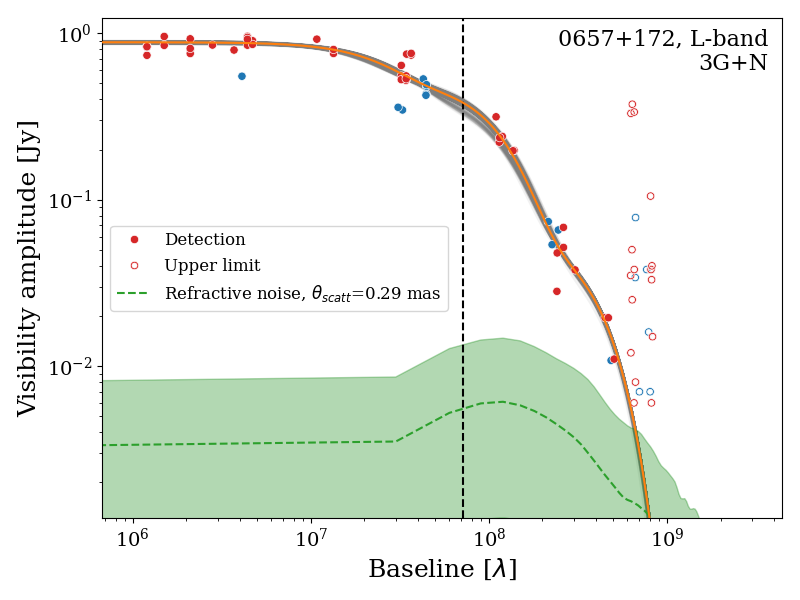}
    \includegraphics[width=0.4\textwidth]{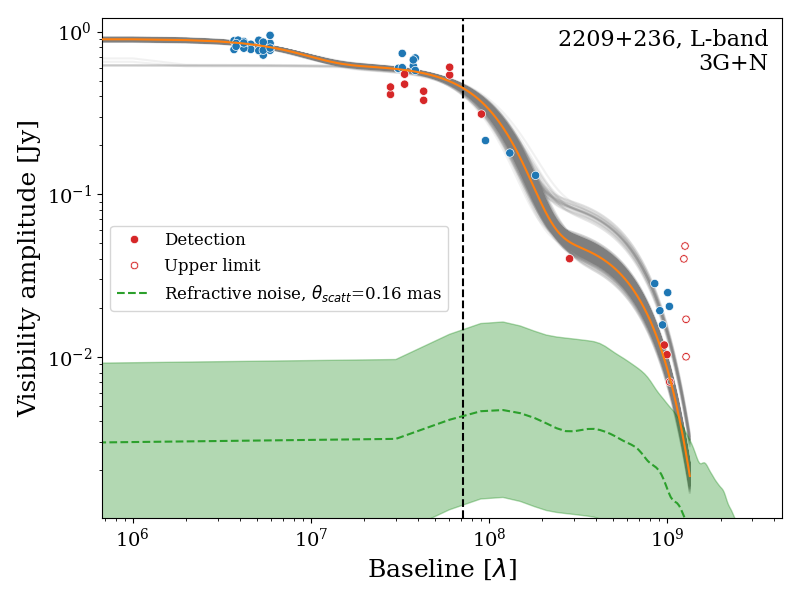}
    \caption{Visibility amplitudes, fitted models, and predicted contributions of refractive noise for \second (\textit{left column}) and \first (\textit{right}). \textit{Top row}: 6\,cm data, for which a two-component Gaussian model adequately describes the data; here, the level of refractive noise falls far below the plot boundaries ($\sim 10^{-12}$\,Jy). \textit{Bottom three rows}: 18\,cm data fitted with models consisting of 1, 2, or 3 circular Gaussian components (top to bottom). The bottom row represents the best-fit model, which adequately fits the data using three Gaussian components. Filled circles denote secure fringe detections, open circles indicate upper limits, and the orange solid line represents the best-fit model. The dashed green line indicates the rms of the refractive noise ($\sigma_\mathrm{noise}$) calculated for the corresponding model, while the green shaded area bounds 95\% of the expected refractive noise distribution. A collection of gray lines shows the best fits derived from random subsets of the data (bootstrapping). For both sources, data from the first (second) observing epoch are colored blue (red).}
    \label{fig:newfit}
\end{figure*}

In Fig.~\ref{fig:newfit}, we present the visibility amplitudes for both sources, overlaid with our different fitted models and the corresponding scattering parameters described above (which represent the maximum possible refractive noise scenario). This refractive noise follows a Rayleigh distribution. Its rms scale parameter, $\sigma_\mathrm{noise}$, is shown as a dashed green line. The 95\% confidence interval for the refractive noise values is plotted as a green shaded area spanning the range $[0.23 \sigma_\mathrm{noise}, 2.72 \sigma_\mathrm{noise}]$. 

Notably, as we increase the number of Gaussian components in our models, the theoretical level of refractive noise decreases. This is a direct consequence of the multicomponent models incorporating more compact features, which in turn imposes a stricter, smaller upper limit on the allowable scattering size $\theta_\mathrm{s}$.

\section{Discussion}
\label{sec:discussion}

\subsection{Parameters of the scattering screen}
In our analysis, we aimed to answer a fundamental question: given the structural models derived in the previous section, what is the maximum possible level of refractive noise, and is it sufficient to account for the fringe detections on the longest space-ground baselines? Adopting a power-spectrum index of $\alpha=5/3$ (characteristic of Kolmogorov turbulence), we explored how different scattering parameters influence the expected refractive noise.

When constructing the source sample for this project, we used the NE2001 electron density model to estimate expected scattering properties, following the assumptions of \citet{johnson_extreme_2016}. According to this model, \first ($b=-26.08^{\circ}$) should not experience significant scattering even at 1.67\,GHz, whereas for \second ($b=9.57^{\circ}$), the expected scattering disk size is $\theta_\mathrm{s} \approx 1$\,mas at 1.67\,GHz. However, our analysis of historical ground-based data (consistent with \citealt{KP22}) reveals no empirical evidence of significant diffractive scatter broadening in either source. 

We fitted models consisting of 1, 2, and 3 circular Gaussian components to the 1.67\,GHz data for both sources. Naturally, as more components were added to the model, the size of the smallest derived component decreased. Because the smallest component sets an upper limit on the allowed scattering size, the simplistic 1G model yielded the largest possible $\theta_\mathrm{s}$, which in turn maximizes the theoretical refractive noise. For \first, regardless of the number of components used (with the allowed maximum $\theta_\mathrm{s}$ ranging from 0.12\,mas to 0.70\,mas), we found that the estimated level of refractive noise is entirely insufficient to account for the detections on the longest baselines (up to 14~ED). 

Conversely, the 1G model for \second permits a much larger scattering size ($\theta_\mathrm{s} = 0.79$\,mas). With this inflated upper limit, the theoretical refractive noise is technically high enough to explain the detections on its longest baselines (up to 7~ED), as seen in Fig.~\ref{fig:newfit}. However, we strongly caution against this interpretation. Not only is the fit quality for the 1G model remarkably poor, but this refractive noise level is only achieved by adopting screen parameters ($\theta_\mathrm{s}=0.79$\,mas, $r_\mathrm{in}=1000$\,km) specifically chosen to absolutely maximize the scattering contribution. Last but not least, refractive noise amplitudes fall slower with increasing baselines compared to a Gaussian. It leads to many upper limits at the longest baselines to lie within the range of expected amplitudes of refractive noise. 

Because the two observational epochs for each source varied significantly in data quality and the number of detections, we did not attempt to model them independently. Nevertheless, overlaying the data reveals little overall evolution in the correlated flux density between the two epochs (scheduled approximately one month apart; see Table~\ref{tab:observations}). Crucially, there are secure longest-baseline detections in both epochs for both sources. Notably, however, \first exhibited a two-fold decrease in its correlated flux density on the longest baselines over this one-month period, establishing a rapid flux-doubling timescale. This variability timescale is perfectly consistent with the inverse-Compton energy-loss timescales expected for electrons radiating at brightness temperatures of $T_\mathrm{b} \approx 10^{12}$\,K \citep{Readhead_1994}, precisely matching our measured value (see Table~\ref{tab:models_err}). This suggests the most compact feature in \first is a flaring component that rapidly cooled or expanded between our observing epochs. 

We conclude that the intrinsic structure of both sources at 1.67\,GHz is best described by the 3G model, without requiring any contribution from refractive scattering noise. From a broader methodological perspective, the simplistic 1G models provide a valuable proxy to test the framework used by \citet{johnson_extreme_2016} and to refine the analysis pipeline planned for the full RadioAstron AGN survey dataset. Although it is difficult to draw definitive, population-level conclusions from only two sources, our results strongly suggest that relying on 1G models oversimplifies the true visibility amplitude distributions. This oversimplification artificially inflates $\theta_\mathrm{s}$ estimates, thereby systematically overestimating the impact of refractive noise on the longest space VLBI baselines.

\subsection{Brightness temperatures}
\label{sec:tb_analysis}

Brightness temperature ($T_\mathrm{b}$) is a critical metric for probing the physical conditions within AGN jets. Specifically, for conventional incoherent synchrotron emission from jet electrons, persistent intrinsic brightness temperatures exceeding $10^{12}$~K are difficult to explain without invoking extreme Doppler boosting or alternative emission mechanisms. At the same time, refractive scattering substructure can artificially enhance visibility amplitudes on long baselines, potentially mimicking the presence of ultra-compact, high-$T_\mathrm{b}$ intrinsic features.

We calculated the redshift-corrected observed and de-scattered brightness temperatures for all model components using the following relation:

\begin{equation}
T_\mathrm{b} = (1+z) \frac{2 \ln{2}}{\pi k_\mathrm{B}} \frac{S \lambda^2}{\theta^2} = 1.22\times 10^{12} (1+z) \frac{S}{\theta^2 \nu^2}
\label{eq:tb_formula}
,\end{equation}

\noindent where $z$ is the redshift, $k_\mathrm{B}$ is the Boltzmann constant, $S$ is the total flux density of the component in Jy, $\lambda$ is the observing wavelength, $\nu$ is the frequency in GHz, and $\theta$ is the component size (full width at half maximum) in mas. 

For the observed $T_\mathrm{b}$ estimates, the component sizes were taken directly from our derived models. To calculate the de-scattered $T_\mathrm{b}$ values, we accounted for scatter broadening by deriving a de-scattered component size as $\sqrt{\theta^2_\mathrm{img} - \theta^2_\mathrm{scatt}}$, where $\theta_\mathrm{img}$ is the size measured from the model fit and $\theta_\mathrm{scatt}$ is the maximum possible scattering size permitted by that specific model (as defined in Sect.~\ref{sec:model}). Inherent to this procedure, the de-scattered $T_\mathrm{b}$ can be calculated for any component in a given model except the smallest one, as its de-scattered size mathematically reduces to zero.

Table~\ref{tab:tb} shows that the derived brightness temperatures in our target sources are generally not extreme. Adopting more complex models with three Gaussian components not only provides a superior fit to the visibility amplitude data but also yields physically reasonable $T_\mathrm{b}$ values. Accounting for relativistic Doppler boosting would reduce these intrinsic brightness temperatures even further. 

Adding a third component to the model allows us to accurately isolate the most compact structure in the source -- likely arising near the apparent jet base -- which correspondingly exhibits the highest brightness temperature. The most compact structures detected in our analysis have sizes of $265$\,$\mu$as and $48$\,$\mu$as for \second and \first, respectively. Finally, a direct comparison of the observed and de-scattered values (Table~\ref{tab:tb}) for corresponding components confirms that scatter broadening does not significantly impact the derived brightness temperatures in these sources.

{We must emphasize that it was possible to use relatively complex models for both sources only due to specially planned observations gathering sufficient amount of quasi-simultaneous space VLBI data in the wide range of sampled baselines, extending up to 1\,G$\lambda$. Previously reported detection of significant contribution of the refractive noise in the 18-cm observations of 3C~273 on baselines of 0.95\,G$\lambda$ \citep{johnson_extreme_2016} were constrained by limited amount of observational data and relied on the NE\,2001 model of the Galactic electron density \citep{NE2001}. However, in regard to the space VLBI data it was demonstrated by \cite{2018MNRAS.474.3523P} and confirmed by us that the NE\,2001-derived scattering might be overestimated. Future studies investigating the substructure of refractive scattering in extragalactic sources should account for this bias in all but the most extreme cases as confirmed by \cite{2026arXiv260910093K}.
}

\begin{table*}[h]
    \centering
    \caption{Brightness temperatures of model components in the L band.}
    \begin{tabular}{c|c|c|c|c|c|c}
        \hline
        \multirow{2}{*}{Source} & \multicolumn{3}{c|}{Observed $T_\mathrm{b}$ (K)} & \multicolumn{3}{c|}{De-scattered $T_\mathrm{b}$ (K)} \\ \cline{2-7} 
                                  & L1 & L2 & L3 & L1 & L2 & L3 \\ \hline
        \multirow{4}{*}{\second} & \multicolumn{3}{c|}{} & $\theta_\mathrm{s}=0.76$ & $\theta_\mathrm{s}=0.39$ & $\theta_\mathrm{s}=0.27$ \\ \cline{2-7} 
                                  & $(5.7\pm0.1)\times10^{11}$ & --- & --- & --- & --- & --- \\ \cline{2-7} 
                                  & $(5.8\pm0.6)\times10^{10}$ & $(3.6\pm1.7)\times10^{11}$ & --- & $(5.9\pm0.7)\times10^{10}$ & --- & --- \\ \cline{2-7} 
                                  & $(9.8\pm0.7)\times10^{9}$ & $(2.5\pm0.1)\times10^{11}$ & $(3.9\pm0.2)\times10^{11}$ & $(9.8\pm0.7)\times10^{9}$ & $(2.7\pm0.1)\times10^{11}$ & --- \\ \hline
        \multirow{4}{*}{\first}  & \multicolumn{3}{c|}{} & $\theta_\mathrm{s}=0.70$ & $\theta_\mathrm{s}=0.42$ & $\theta_\mathrm{s}=0.12$ \\ \cline{2-7}
                                  & $(2.2\pm0.7)\times10^{11}$ & --- & --- & --- & --- & --- \\ \cline{2-7}  
                                  & $(2.0\pm0.1)\times10^{9}$  & $(6.3\pm0.4)\times10^{11}$ & --- & $(2.0\pm0.1)\times10^{9}$ & --- & --- \\ \cline{2-7} 
                                  & $(5.4\pm0.4)\times10^{11}$ & $(2.0\pm0.1)\times10^{9}$  & $(4.1\pm1.3)\times10^{12}$ & $(5.4\pm0.4)\times10^{11}$ & $(2.0\pm0.1)\times10^{9}$ & --- \\ \hline               
    \end{tabular}
    \tablefoot{$\theta_\mathrm{s}$ is the angular size of the scattering kernel in mas used for de-scattering.}
    \label{tab:tb}
\end{table*}

\section{Conclusions}
\label{sec:conclusion}

We have performed unique ground-to-space VLBI observations of the quasars \second and \first using RadioAstron at 1.67~GHz and 4.8~GHz. We successfully detected both sources on baselines extending up to 14~ED and analyzed whether these detections represent intrinsic source structure or should be attributed to refractive scattering effects. Our findings are summarized as follows:

\begin{enumerate}

\item For \second, we found that refractive noise can only explain the longest-baseline detections if the structural model quality is significantly sacrificed and interstellar medium parameters are deliberately chosen to favor maximum scattering. More physically representative multicomponent models (3G) reduce the expected refractive noise to levels well below our detections.

\item For \first, there is no significant evidence of refractive scattering contribution; the observed visibility amplitudes are entirely consistent with intrinsic source structure even under scattering-maximizing assumptions.

\item The source variability timescale observed on the smallest detected spatial scales, $265\,\mu$as for \second and $48\,\mu$as for \first, aligns well with the expected timescales for inverse-Compton energy loss in electrons with the measured brightness temperatures of $T_\mathrm{b} \approx 10^{12}$\,K.

\item For all derived Gaussian model components, the brightness temperatures remain within the limits of the Compton catastrophe after accounting for relativistic Doppler boosting.

\item This study emphasizes that caution is required when interpreting sparsely sampled, non-imaging space VLBI data. Oversimplified single-component models tend to overstate component sizes, thereby artificially inflating the predicted impact of refractive noise on the longest baselines.

\end{enumerate}

\section*{Data availability}
The underlying RadioAstron data catalog together with the quality assurance records and non-detection upper-limit parameters used in this article are available in the Zenodo repository \url{https://doi.org/10.5281/zenodo.24011133} \citep{lisakov_2026_24011133}.

\begin{acknowledgements}
The authors thank Aditya Tamat and the anonymous referee for thorough reading of the manuscript and providing useful feedback. The authors thank Frank Ghigo for explaining the GBT-specific procedures that help in the amplitude calibration and Dave Jauncey for sharing his ideas that helped to better schedule observations.
The RadioAstron project is led by the Astro Space Center of the Lebedev Physical Institute of the Russian Academy of Sciences and the Lavochkin Scientific and Production Association under a contract with the State Space Corporation ROSCOSMOS, in collaboration with partner organizations in Russia and other countries.
{ We used in our work the Astrogeo VLBI FITS image database, DOI:~10.25966/kyy8-yp57, maintained by Leonid Petrov.}
{The European VLBI Network is a joint facility of independent European, African, Asian, and North American radio astronomy institutes. Scientific results from data presented in this publication are derived from multiple EVN projects.}
{The National Radio Astronomy Observatory and Green Bank Observatory are facilities of the U.S. National Science Foundation operated under cooperative agreement by Associated Universities, Inc.}

\end{acknowledgements}

\bibliographystyle{aa}
\bibliography{scattering1}

\end{document}